# Three-dimensional integration of complementary metal-oxide-semiconductor circuits by stacking flexible foils

*Agata Piacentini[1,2], Dmitry K. Polyushkin[3], Fatemeh Khorramshahi[4,#], Burkay Uzlu[1], Alexander Löwen[5], Prabhat Kumar Dubey[6,&], Holger Kalisch[7], Michael Heuken[7,8], Andrei Vescan[7], Zhenxing Wang[1], Max C. Lemme[1,2], Gianluca Fiori[6], Tapio Mäkelä[4], Sanna Arpiainen[4], Karl-Magnus Persson[4], Thomas Mueller[3], and Daniel Neumaier[1,5,*]*

[1] AMO GmbH, Advanced Microelectronic Center Aachen, Aachen, Germany
[2] Chair of Electronic Devices, RWTH Aachen University, Aachen, Germany
[3] Institute of Photonics, TU Wien, Vienna, Austria
[4] VTT Technical Research Center of Finland, Espoo, Finland
[5] Chair of Smart Sensor Systems, Bergische Universität Wuppertal, Wuppertal, Germany
[6] Dipartimento di Ingegneria dell’Informazione, Università di Pisa, Pisa, Italy
[7] Compound Semiconductor Technology, RWTH Aachen University, Aachen, Germany
[8] AIXTRON SE, Herzogenrath, Germany

* Email: neumaier@amo.de
# Present address: Cambridge Graphen Center, Department of Engineering, university of Cambridge, Cambridge, United Kingdom
& Present address: IHP Microelectronics, Frankfurt (Oder), Germany

**ABSTRACT:**

Three-dimensional (3D) vertical integration of transistors and electronic devices is a promising route to increase the device count and computational power of microprocessors and memory. Traditional methods for 3D circuit integration rely on monolithic structures, in which different layers are processed sequentially, leading to long processing times and increased complexity, ultimately limiting the number of layers. Inspired by the production process of thin film electrolyte capacitors, we propose a new method for the ultradense three-dimensional integration of complementary metal-oxide-semiconductor (CMOS) circuits by stacking thin flexible foils and provide a proof-of-concept demonstration of this approach using the two-dimensional semiconductors $MoS_2$ and $WSe_2$.

## INTRODUCTION

The lateral scaling of transistors has been the driving force behind increasing the device count on a microprocessor for decades, a principle known as Moore’s law [1]. This development has led to increased computing power, reduced energy consumption and lower costs. However, in the recent years, the pace of lateral scaling has slowed down and is encountering increasing challenges and physical barriers. An alternative approach to further increase the device count per chip is three-dimensional (3D) integration, where electronic devices are not only placed in a two-dimensional plane but also stacked on top of each other [2-4]. This approach can significantly improve bandwidth while also reducing power consumption through shared power management circuitry. For floating gate-based memory devices 3D hetero-integration is currently well established, with more than 100 layers being processed on top of each other on a single die [5,6]. The main limitation of this approach is, that the production time and effort scale nearly linearly with the number of layers.

In this work, we propose an alternative approach for 3D integration of CMOS circuits using a thin-film transistor process on a flexible foil and subsequent layer stacking [7], either by conventional bonding or by folding, to achieve 3D integration. Figure 1a) schematically illustrates four different integration schemes involving stacking, folding and rolling. Stacking is the most straightforward approach from a technological point of view and can be implemented via a conventional wafer bonder. However, folding, either vertically or laterally, has the potential to significantly increase the throughput, as it can be integrated in a roll-to-roll, or more precisely, a roll-to-stack process (see Figures 1b and 1c) enabling a continuous production process. Rolling, which is already used in the fabrication process of thin film electrolyte capacitors [8], is probably the fastest of these approaches, but there are significant difficulties especially in aligning the interconnects between different layers, because the radius is continuously changing. For all approaches it is essential that the electronic circuits are fabricated on a thin film substrate.

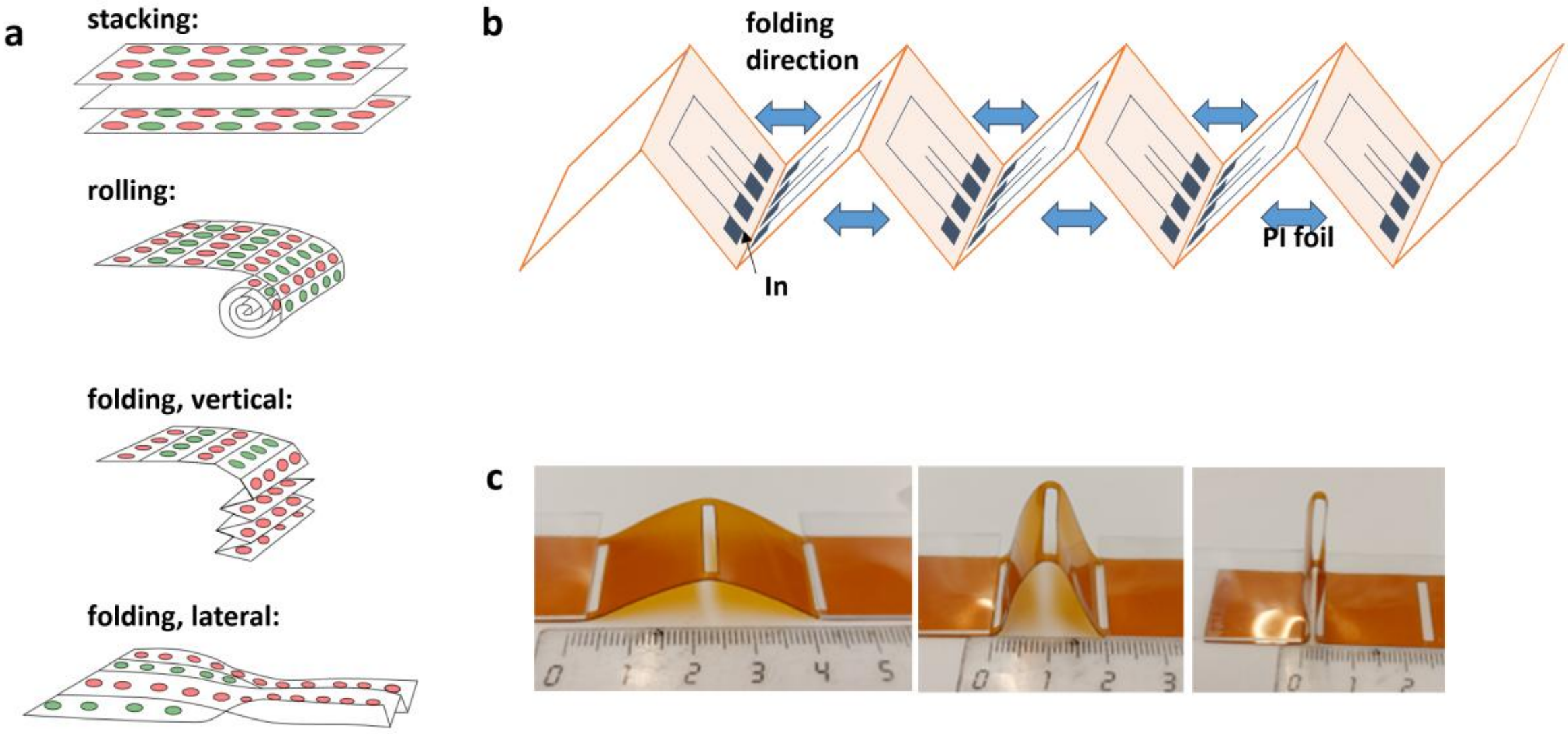

**Figure 1**: (a) Artistic illustration of 3D integration by stacking, folding and rolling (b) Schematic folding concept, which can be implemented with a roll-to-stack machine. (c) Optical image of a folding process test for polyimide (PI) foil, where a perpendicular slit eases the folding for the PI substrate.

Two-dimensional materials, such as the semimetallic graphene or semiconducting transition metal dichalcogenides (TMDCs), are currently considered promising materials for thin-film-transistor applications, particularly in flexible electronics [9-12]. MOSFETs based on TMDCs as the semiconductor channel materials have already demonstrated excellent performance metrics including high on/off ratios, high on-current densities and sub-threshold swings close to the thermal limit. These characteristics make them competitive with, or even superior to established thin film transistor (TFT) materials including polycrystalline silicon and metaloxide-based semiconductors [13]. A key advantage of TMDC-based logic devices is, that both N-type metal-oxide-semiconductor (NMOS) and P-type metal-oxide-semiconductor (PMOS) FETs can be realized with similar performance [14], which is crucial for high-performance CMOS logic. Additionally, the processing of TMDC-based materials is compatible with flexible foil substrates, since only low-temperature processes are involved and the materials themselves have excellent mechanical flexibility. In addition to TFT applications, TMDC-based semiconductors are currently considered as viable option for ultra-scaled transistors, enabling gate lengths well below the limits of silicon, while maintaining excellent switching behavior [15,16]. Their potential application in high-performance logic is being considered around the so-called A2-node in 2037 [17].

## Results

In this work we used the TMDC materials $MoS_2$ and $WSe_2$ as semiconducting channel materials for the NMOS and PMOS FETs, respectively. Both channel materials were grown by metal-organic chemical vapor deposition (MOCVD) on a sapphire substrate [18] and subsequently transferred onto a 7 µm thick mechanically flexible polyimide (PI) foil through a wet transfer technique. Using conventional TFT processing and optical lithography bottom gate NMOS and PMOS FETs and integrated circuits were realized in the geometry schematically illustrated in Figure 2a (see Methods and Figure S1 in the Supplementary Information for more detail on the fabrication process). An optical image of a CMOS inverter is presented in Figure 2b, with the channels of the $MoS_2$ and $WSe_2$ transistors highlighted in green and violet, respectively. The local encapsulation by $Al_2O_3$ of the $MoS_2$ channel is visible as a darker shadow around the channel. This encapsulation is essential to protect the $MoS_2$ channel during the fabrication process of the second transistor, in our case, $WSe_2$.

Typical transfer characteristics of the fabricated transistors on PI are shown in Figure 2c. The $MoS_2$ and $WSe_2$-FETs behave as NMOS and PMOS FETs, respectively, demonstrating excellent symmetrical performance with respect to 0 V, with similar current levels, mobilities, ON/OFF ratios, and hysteresis. Additional statistical data on the transistors' measurements on both rigid and flexible substrates are provided in the Supplementary Information, including device-to-device variations in the transfer characteristics, threshold voltage $V_{TH}$, and charge carrier mobility. The $V_{TH}$ values are positive for NMOS transistors and negative for PMOS transistors, which is crucial for the proper functioning of most common CMOS circuits in electronics, such as an inverter.

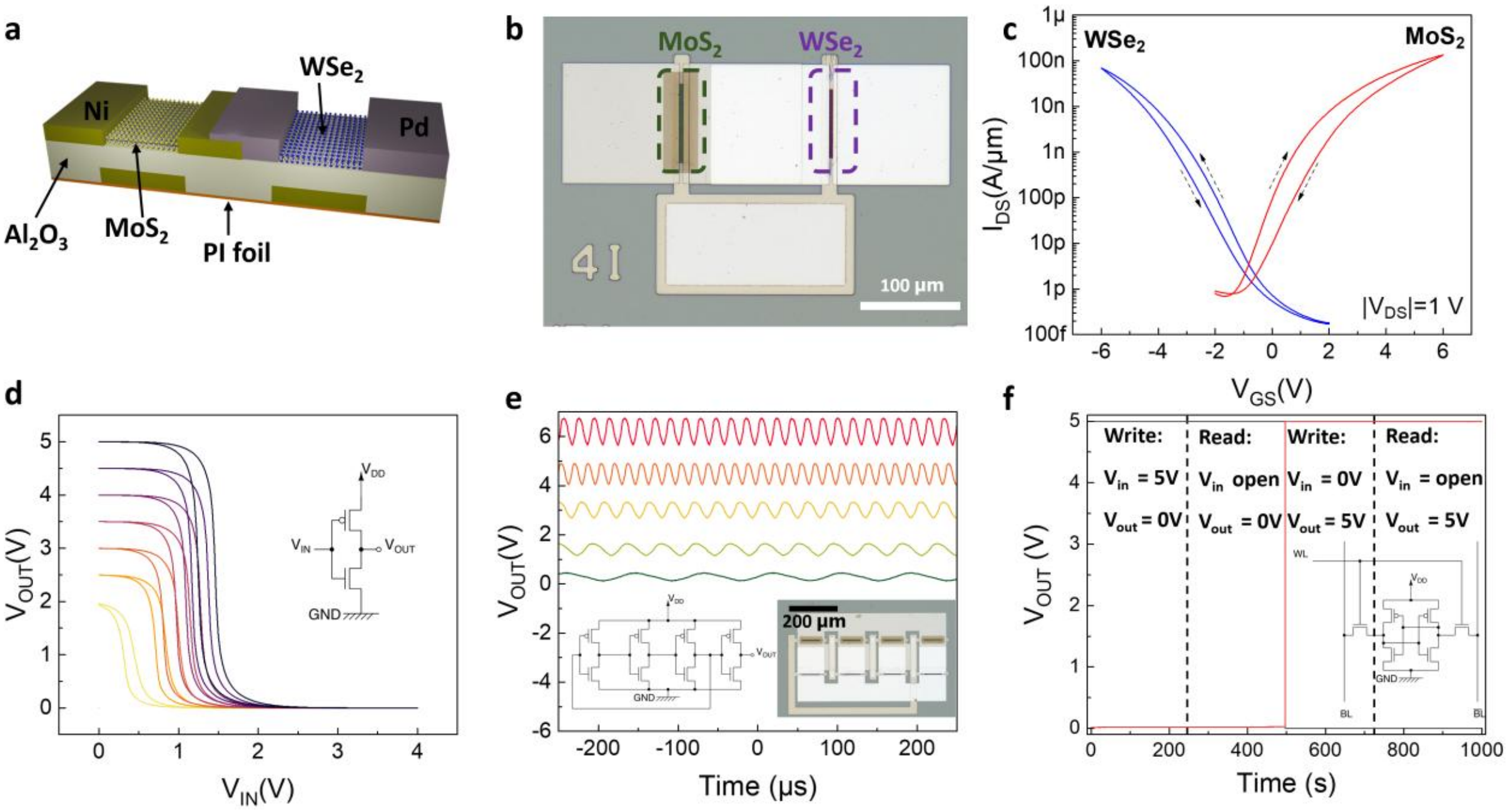

**Figure 2**: Flexible CMOS logic circuits based on $MoS_2$ NMOS-FETs and $WSe_2$ PMOS-FETs. (a) Cross-sectional schematic diagram of the two types of devices integrated on the same flexible PI substrate. (b) Optical image of a CMOS inverter. The dashed lines indicate the location of the $MoS_2$ and $WSe_2$ channels, which are coloured green and violet in-between the two electrodes, respectively. (c) Transfer characteristics of a $MoS_2$ NMOS-FETs in red and $WSe_2$ PMOS-FETs in blue at a $|V_{DS}| = 1$ V. The forward and reverse sweep directions are marked with arrows. (d) Voltage transfer characteristics of the flexible inverter at $V_{DD}$ from 2 V to 5 V in 0.5 V steps with the corresponding circuit schematic. (e) Flexible ring oscillator output signal at different supply voltages shown with a y-axis offset for $V_{DD} = 5$ V to 9 V in 1 V steps with a circuit schematic and an optical micrograph as insets at the bottom. (f) Output voltage of an NMOS-based SRAM cell.

Using this fabrication process for NMOS and PMOS FETs on the same substrate, several CMOS logic circuits were fabricated on a flexible substrate as test devices. Inverters are a fundamental core logic element widely used in digital and analog electronics. Figure 2d shows the circuit schematic and voltage transfer characteristic (VTC) of a CMOS TMDC inverter (simulations of the circuits, which have aided the design of the fabricated devices and other integrated circuits are shown in the Supporting Information). The VTC, measured at different supply voltages (from $V_{DD} = 2$ V to $V_{DD} = 5$ V), shows very good input and output matching for all $V_{DD}$ with a gain of 27, a total noise margin of 0.64 and an average static power consumption equal to 6.71 pW at $V_{DD} = 5$ V. The values are excellent for TMDC based inverters on rigid and flexible substrates [14]. The performance of the inverters on flexible foil was also compared to that of inverters on rigid substrate. The VTC curves of 15 circuits at $V_{DD} = 5$ V for both rigid and flexible substrates are presented in Figure S3a and S3b, respectively. While the peak performance parameters are similar for both substrates, the inverters on the flexible substrate show a slightly larger spread, which is consistent with the variability observed for the individual transistor transfer characteristics.

To further validate the circuit integration, we fabricated and experimentally characterized three-stage ring oscillators. This allowed us to assess the feasibility and performance of cascading individual inverter stages within a functional circuit configuration. The ring oscillators, which integrated 4 $MoS_2$-FETs and 4 $WSe_2$-FETs together, were realized by integrating three inverter stages in a closed-loop configuration, as illustrated in the inset of Figure 2e (simulations of the ring oscillator circuit are presented in figure S7). A fourth inverter stage was included to decouple the inverter loop from the capacitances of the measurement setup. To achieve oscillations, the phase difference for one complete cycle of a signal circulating through the ring must be $2\pi$, and the gain of each individual inverting stage must be sufficient to compensate for any losses. To meet these criteria, all inverting stages must operate stably with a voltage gain exceeding unity, ensuring a high noise margin for robust and reliable performance. In addition, the output voltage must match the required input voltage of the inverter. Figure 2e shows the output voltages for five supply voltages, ranging from $V_{DD}$ = 5 V to $V_{DD}$ = 9 V in 1 V steps (the equivalent graph in the case of rigid substrate is shown in Figure S3c). At $V_{DD}$ = 9V, the oscillation frequency is 52.4 kHz, corresponding to a propagation delay of $\tau_{pd} = 1/(2nf)$ = 3.2 µs per stage, where $n$ is the number of stages and $f$ is the fundamental oscillation frequency. Prior studies on TMDC based ring oscillators both on flexible [20,21] and rigid [22-24] have shown frequencies exceeding 10 MHz with propagation delays down to a few ns. The oscillation frequency of this work is mainly limited by the long channel length (L = 4 µm), large parasitic capacitances caused by the overlaps in the design between the gate and source-drain, as well as the mobility on the order of 1 $cm^2/Vs$ in the channel material. A bending test of the ring oscillators was conducted to prove the robustness of the oscillations under bending and after 1000 bending cycles (see Figure S4).

As further demonstrations, circuit SRAM cells (Figure 2f and figure S8) and multiplexers (MUX) using CMOS transmission-gates (Figure S5 and S6) were successfully realized, highlighting the high level of maturity of our TMDC-based CMOS technology on foil. These results demonstrate, that integrated CMOS circuits can be realized monolithically on flexible foil using TMDC materials in a scalable manner.

After successfully demonstrating basic logic circuits, we extended our approach towards multi-layer 3D integration by stacking multiple circuit foils with vertical interconnects. In a first demonstration, we present the passive interconnection of metal layers. To that purpose, three foils were bonded together, where circuits connected from the bottom to the top layer were characterised. The Indium bumps served as both, the electrical interconnects between the foils and also mechanical link, enabling the bonding process to be carried out at a relatively low temperature of 160 °C. In our three-foil thick demonstrator stack, metal routes were placed on the top and bottom foils, whereas the middle foil contained only through-foil vias. The global interconnects constituted of 100 µm wide Indium pillars. These large connectors were needed to effectively stabilized the substrate suspension. In order to minimize the area consumption of interconnects in highly integrated circuits the addition of smaller, local connectors alongside is, of course possible. However, to minimize the complexity for this demonstration, only large global connectors were made. A photo of the three stacked layers of flexible substrates is shown in Figure 3a. The resistance values for three characterized metal lines including interconnects, that connect the bottom substrate to the top substrate, through the middle substrate, are shown in Figure 3b, demonstrating successful realization of interconnections between and through different layers. A microscope image of the 3D stacked layers, with an enlarged image of the vias in the inset, is shown in Figure 3c.

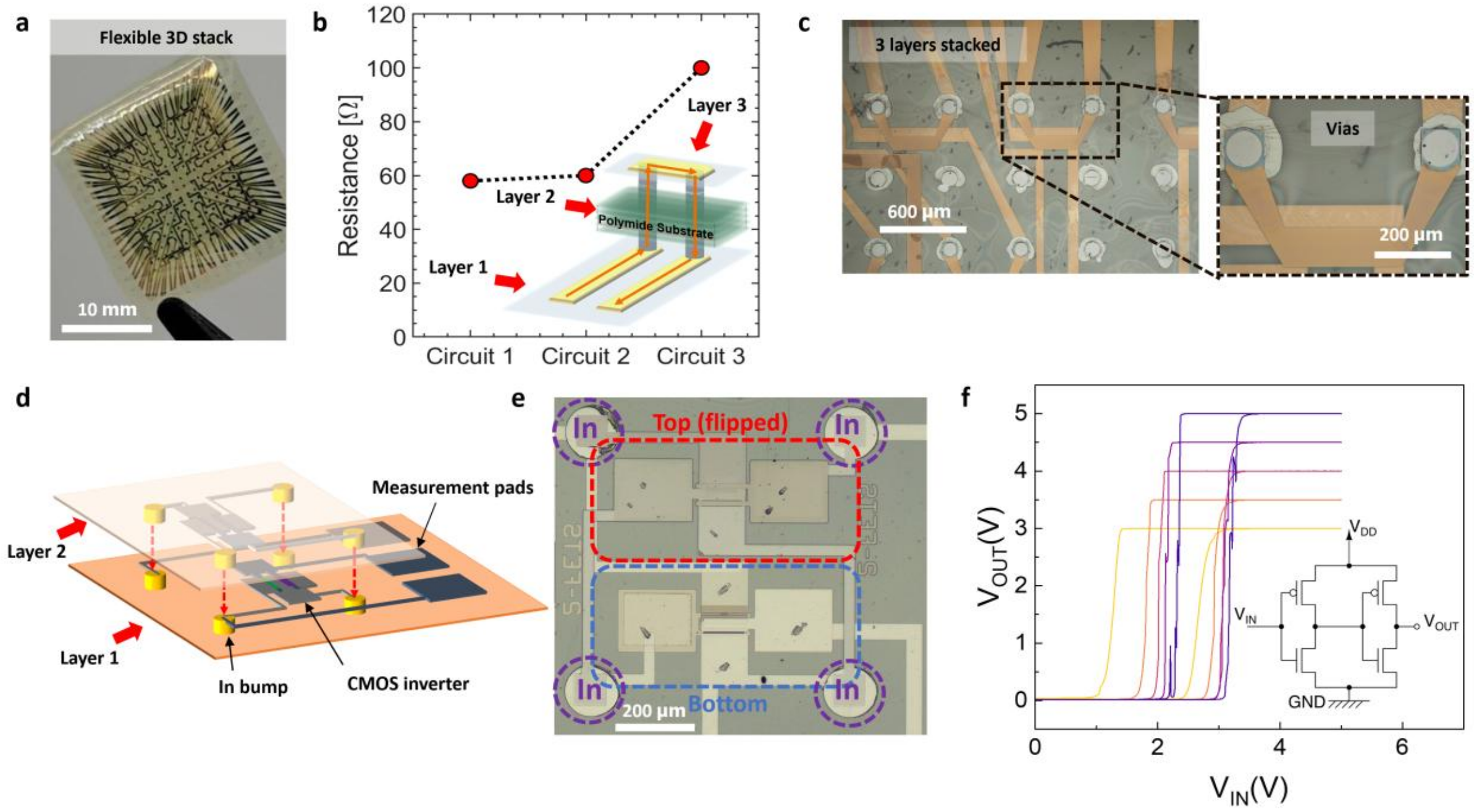

**Figure 3**: 3D integration using indium (In) bumps stacked on flexible foils. (a) Optical image of the stacked foil demonstrator (b) Resistance values of three interconnect routes through the 3-layer stack. Inset: 3D schematic of the routing path. (c) Optical micrograph of the connected foils with a zoom-in image of the vias. (d) 3D representation of In bumps stacked on logic devices. (e) Optical microscopy image of a double-inverter circuit with 3D integration using In bumps: the bottom foil inverter is highlighted in the blue box, the top foil inverter in the red box, and In bumps in the purple circles. (f) Transfer characteristics of the double-inverter circuit measured after 3D stacking at $V_{DD}$ from 3 V to 5 V in 0.5 V steps. Inset: circuit schematic.

In our second demonstration, we extend our proof-of-concept to include the connection of functional CMOS circuitry. As a simple test structure, two CMOS inverters were interconnected, with each inverter placed on a separate foil. As in the previous demonstration, the foils were connected using indium bumps. Figure 3d provides a schematic representation of the interconnections between the two foils, and Figure 3e shows an optical image of the stacked double-inverter circuit. The measurements of the devices are performed by connecting the circuits to measurement metal pads located at the edge of the bottom foil through metal lines. Figure 3f shows the VTC of a stacked double-inverter circuit via the method described above. As anticipated with two inverters connected in series, the output remains low at low input voltage and transitions to high at high input voltage across all supply voltages, ranging from $V_{DD}$ from 3V to 5V. The switching gain and noise margin are comparable to those of single inverters on one foil. A slightly larger hysteresis compared to single inverters is present, which originates from additional capacitances due to the interconnections.

## DISCUSSION

Having successfully demonstrated a proof-of-concept for the 3D integration of logic CMOS circuits on flexible foils using layer stacking, we now discuss the broader implications of our findings and address the challenges that must be overcome for future scaling and applications. To enable integration through a more continuous process, such as folding in a roll-to-stack manner, the development of a specialized folding tool will be necessary. This tool must also incorporate a high-accuracy alignment process. For high-performance logic applications, merely increasing the number of layers is insufficient to advance the current state-of-the-art. A significant reduction in the lateral device geometry will also be necessary, requiring advanced lithography techniques, particularly extreme ultraviolet (EUV) lithography, adapted for foil-based substrates. While this approach is feasible, it still demands substantial development and adaptation. Additionally, heat management will pose a major challenge. In conventional silicon CMOS microprocessors, heat dissipation is already a limiting factor. With increased device density on flexible foils—which have much lower thermal conductivity than silicon—heat management is likely to become the most critical issue in this 3D integration scheme. To address this issue, intermediate cooling layers, such as those based on Peltier elements, could be introduced to facilitate effective heat dissipation. Alternatively, applications that are less affected by heat management challenges, such as memory or new computing concepts like neuromorphic computing with memristive devices [24], could benefit also from the ability to interconnect devices in three dimensions.

Beyond classical computing devices, the three-dimensional stacking of foils with electronic components could be highly beneficial for flexible sensor systems. In this application scenario, the stacking approach would enable the hetero-integration of foils with different functionalities, each based on distinct semiconductor technologies. For example, one could combine TMDC-based readout electronics on one foil with graphene-based sensors and organic solar cells on others. Since each component is fabricated on a separate foil, the individual manufacturing processes remain decoupled. This allows the use of the most suitable technology for each functionality.

## METHODS

*Device fabrication*: A schematical illustration of the whole fabrication process is depicted in Figure S1. For the flexible substrate material, a 7 µm thick PI films is spin coated on top of a rigid Si chip The PI is then cured at 350°C for 30 minutes. Throughout the whole fabrication of the FETs, Si served as a support for the flexible substrate and the PI foil is released after the fabrication process is completed.

Both $MoS_2$ and $WSe_2$ FETs are fabricated in bottom-gate configuration. At first, photolithography is performed for structuring the common gate electrode of both transistors, followed by evaporation of 5 nm Ti + 30 nm Pd. Subsequently the structure is covered with 30 nm of $Al_2O_3$ as the dielectric layer, using atomic layer deposition (ALD) at 200°C. After etching the vias on top of the common gate electrode with reactive ion etching (RIE), The first type of transistor is then fabricated using MOCVD-$MoS_2$ as the channel material. Three films, namely h-BN+$MoS_2$+h-BN are transferred onto the gate insulator, subsequently, using three established wet transfer process, which has been described elsewhere before [26]. The commercially available monolayer of CVD grown hBN is used to passivate the $MoS_2$ layer. This encapsulation ensures, that the threshold voltage does not shift after the $Al_2O_3$ encapsulation [26]. For structuring the $MoS_2$ channel a dry etching process based on $CF_4$ and $O_2$ process is used. The material is contacted via structured Ni edge contacts using e-beam evaporation. Edge contacts have been realized using a similar process as described in [13]. First, the hBN/ $MoS_2$/hBN stack is etched in the contact area by dry etching with $CF_4$. Subsequently, i.e. without removing the photomask for the etching, Ni is deposited by e-beam evaporation and patterned by a lift-off process. This ensures perfect alignment of the etched area and the contact metallization. The contact resistance for this process is of order 100 kΩµm [27], which is sufficiently low for the micron-scale devices reported here. Subsequently, a local encapsulation (evaporated $Al_2O_3$) is selectively deposited only on top of the $MoS_2$ channel by e-beam evaporation. This local encapsulation of $MoS_2$ protects the channel during the second half of the process, specifically during the $WSe_2$ dry etching process, which would also etch the hBN/ $MoS_2$/hBN stack, and enables the already present gate and dielectric layers to serve also for the second type of FET. MOCVD-grown $WSe_2$ is transferred in between two monolayers of h-BN following the previous procedure to the entire chip. Again, the hBN increases the stability of $WSe_2$ and enables stable operation also of the PMOS FETs under ambient conditions. The second channel is subsequently patterned via a dry etching process based on $CF_4$ and $O_2$. Subsequently 50 nm of Pd was deposited as contact material for the second Transistor.

*Electrical characterization*:

All electrical measurement were done in a needle probe station under ambient conditions at room temperature. To enable reliable probing of the devices on PI substrate, the foil was always attached to a metal (for probing under bend conditions) or silicon (for probing substrate in the flat state) during the measurement.

*Stacking process:*

To facilitate the bonding and realize vertical interconnects between the PI-layers, ~3 µm thick In pillar connector bumps were evaporated on the substrates using a lift-off process. Deep etching of the PI substrate to form vertical vias was performed using a thick photo resist in addition to a 60 nm $SiO_2$ protection layer and oxygen plasma. The via openings were then filled using evaporation of indium (In) to fully extend through the substrate, serving as connection points to the layers above and below. To ensure a homogeneous distribution of force during bonding, the global connectors were evenly distributed over the substrate. For the bonding, different substrate area sizes were used to be able to characterize the circuits using pads placed on the bottom substrate. Thus, the bottom substrate was 13x13 mm while the other substrates were 9x9 mm, enabling electrical probing along the edges of the bottom substrate. During bonding, the flexible substrates remained on the Si carrier substrates as the flip-chip bonder (Karl Suss FC150) allows for alignment via IR-camera even though the carrier substrates were not transparent to visible light. The silicon carrier was removed after bonding. For the bonding process, the indium was heated to 160 °C. When combined with an applied downforce (DF) of 500 g, the melted indium crushed the natural indium oxide, allowing the formation of ohmic In-In contacts.

## DATA AVAILABILITY

The data that support the findings of this study are available within the main text and Supplementary Information. Any other relevant data is available from the corresponding author upon reasonable request. Source data are provided with this paper.

## AUTHOR CONTRIBUTION

A.P. and D.P. designed, fabricated and characterized the TMDC based devices. B.U. supported the electrical characterization. A.L. supported the device fabrication. F.K. performed the bonding of the foils with support from S.A. and K.-M.P.. H.K., A.V. and M.H. contributed to the TMDC growth. P.K.D., G.F. and T.M. performed device simulations. Z.W. and T.M. contributed to the device design and data interpretation. D.N. and A.G. drafted the manuscript. All authors revised the manuscript. D.N., T.M., S.A., G.F. and M.L. supervised the project. All authors have discussed the results and commented on the manuscript.

## COMPETING INTERESTS

The authors declare no competing interests.

## ACKNOWLEDGMENT

The authors would like to acknowledge the support provided by the European Union’s Horizon 2020 and Horizon Europe research and innovation program under the grant agreements ORIGENAL (grant no. 863258), 2D-EPL (952792), 2D-PL (101189797), the ERC Synergy SKIN2DTRONICS (101167218), and the Deutsche Forschungsgemeinschaft (DFG, German Research Foundation) through the grant MOSTFLEX (LE 2440/7-1, WA 4139/3-1), LATINO (NE 1633/9-1), and TRR404 Active-3D (528378584).

# Supplementary information:

# Three-dimensional integration of complementary metal-oxide-semiconductor circuits by stacking flexible foils

*Agata Piacentini[1,2], Dmitry K. Polyushkin[3], Fatemeh Khorramshahi[4,#], Burkay Uzlu[1], Alexander Löwen[5], Prabhat Kumar Dubey[6,&], Holger Kalisch[7], Michael Heuken[7,8], Andrei Vescan[7], Zhenxing Wang[1], Max C. Lemme[1,2], Gianluca Fiori[6], Tapio Mäkelä[4], Sanna Arpiainen[4], Karl-Magnus Persson[4], Thomas Mueller[3], and Daniel Neumaier[1,5,*]*

[1] AMO GmbH, Advanced Microelectronic Center Aachen, Aachen, Germany
[2] Chair of Electronic Devices, RWTH Aachen University, Aachen, Germany
[3] Institute of Photonics, TU Wien, Vienna, Austria
[4] VTT Technical Research Center of Finland, Espoo, Finland
[5] Chair of Smart Sensor Systems, Bergische Universität Wuppertal, Wuppertal, Germany
[6] Dipartimento di Ingegneria dell’Informazione, Università di Pisa, Pisa, Italy
[7] Compound Semiconductor Technology, RWTH Aachen University, Aachen, Germany
[8] AIXTRON SE, Herzogenrath, Germany

* Email: neumaier@amo.de
# Present address: Cambridge Graphen Center, Department of Engineering, university of Cambridge, Cambridge, United Kingdom
& Present address: IHP Microelectronics, Frankfurt (Oder), Germany

# Fabrication of CMOS circuits

The schematic fabrication process of the CMOS circuits is described in the methods section and schematically illustrated in Figure S1. For clarity the hBN-$MoS_2$-hBN and hBN-$WSe_2$-hBN layers in step 4 and 7, respectively, are displayed only locally, although the layers have been transferred over the entire chip.

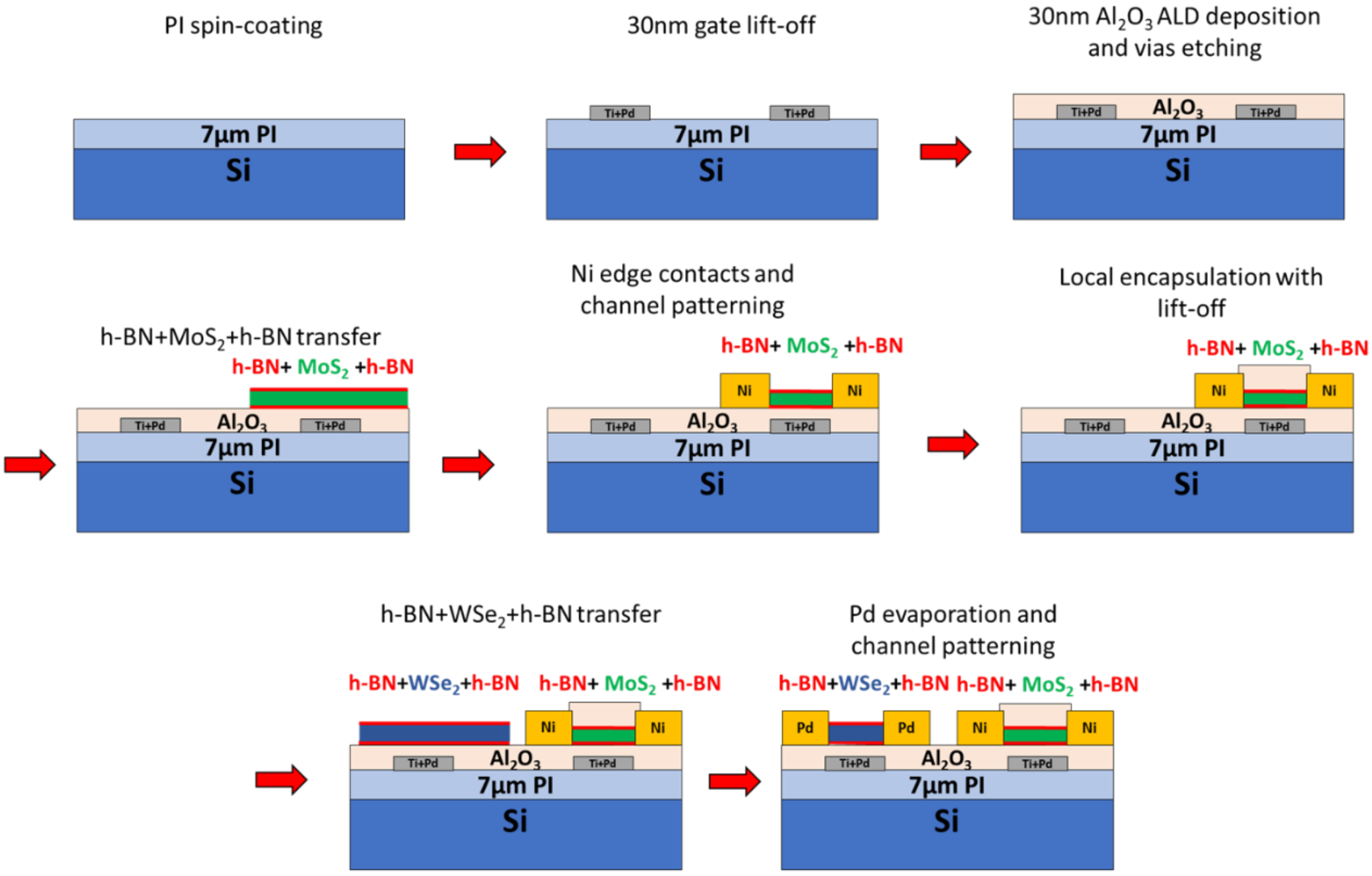

**Figure S1** Schematic of the fabrication process to realize CMOS logic circuits based on 2D material with a full integration of the $MoS_2$- and $WSe_2$-FETs.

# Statistics of electrical characteristics for PMOS, NMOS FETs and CMOS inverters

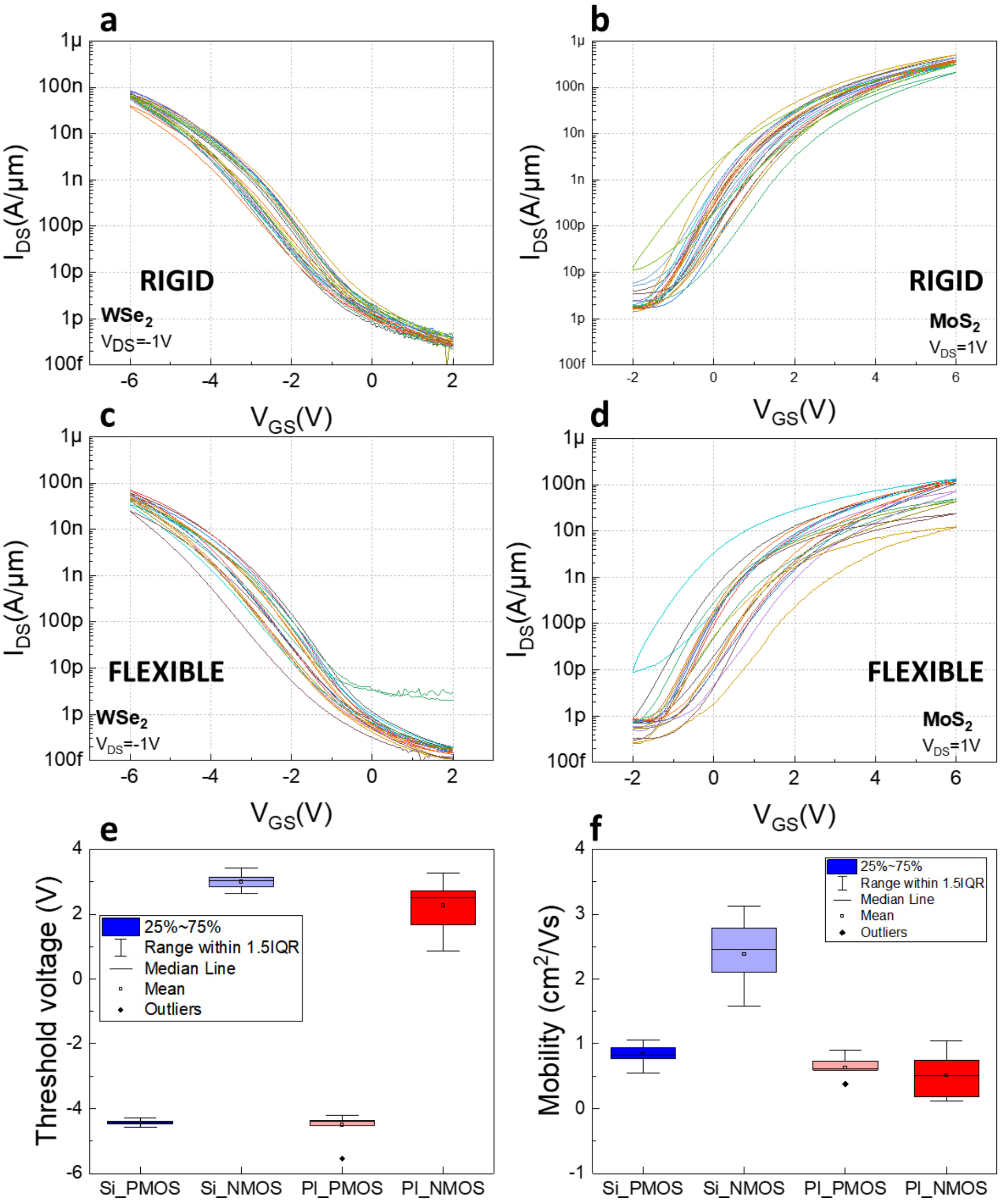

**Figure S2** (a) Transfer characteristics of 15 $WSe_2$ and (b) 15 $MoS_2$-FETs on a rigid substrate. (c) Transfer characteristics of 15 $WSe_2$ and (d) 15 $MoS_2$-FETs on a flexible substrate. Channel dimensions for both types of channels and substrates: L = 4 μm, W = 80 μm. Statistical values of the (e) $V_{TH}$ and (f) μ for the NMOS and PMOS depending on to the type of substrate. A wider variability in the case of flexible substrates is observed, which could originate from the higher roughness of the PI substrate compared to the typical silicon planar substrate.

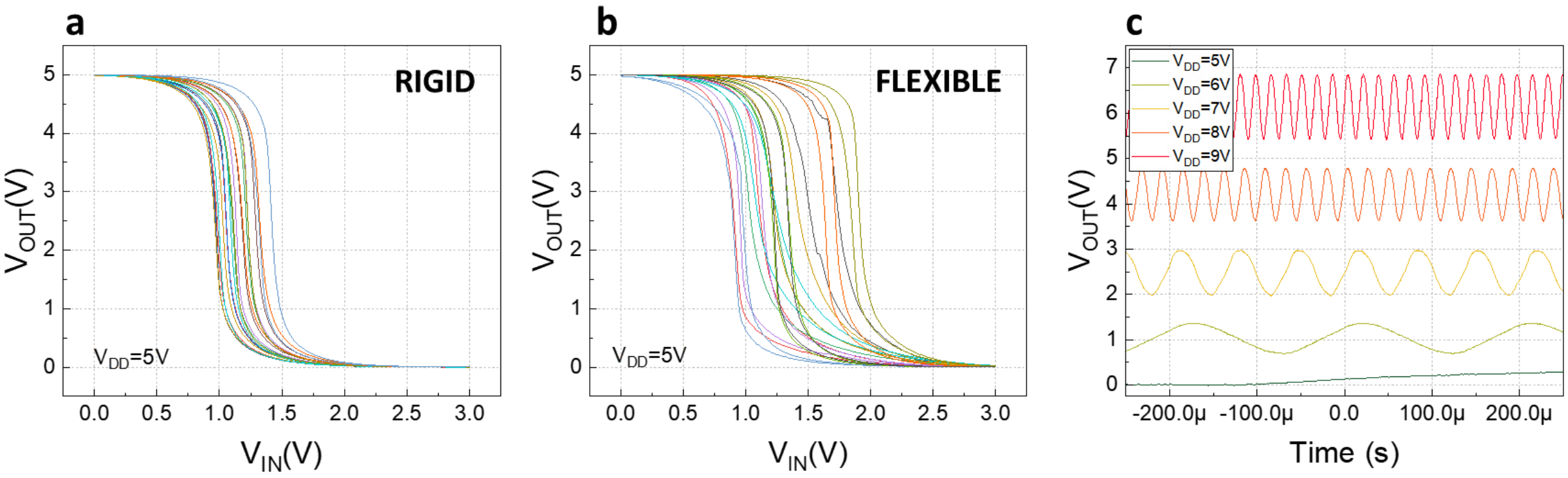

**Figure S3** VTCs of 2D material-based of several CMOS inverters (a) on a rigid substrate and (b) on a flexible substrate at $V_{DD}$ = 5 V. (c) Ring oscillator output signal for different supply voltages depicted with y-axis offset for $V_{DD}$ = 5 V to 9 V with circuit schematic.

# Bending tests on the ring oscillators

For testing the devices under bending conditions the PI foil was placed on cylindrical surfaces with varying radii to control the amount of strain applied as previously shown [14]. The radii used were 25.4 mm, 12.7 mm, and 6.4 mm, corresponding to strain values of 0.028, 0.055, and 0.11, respectively. Three ring oscillators were measured while bent on these cylinders. The PI foil was then subjected to bending cycles and measured in a flat state after 1, 10, 100, and 1,000 cycles. The oscillation frequency and amplitudes are displayed in Figure S4c and S4d, respectively. Despite the frequency decrease, the circuit functionality was maintained throughout the test.

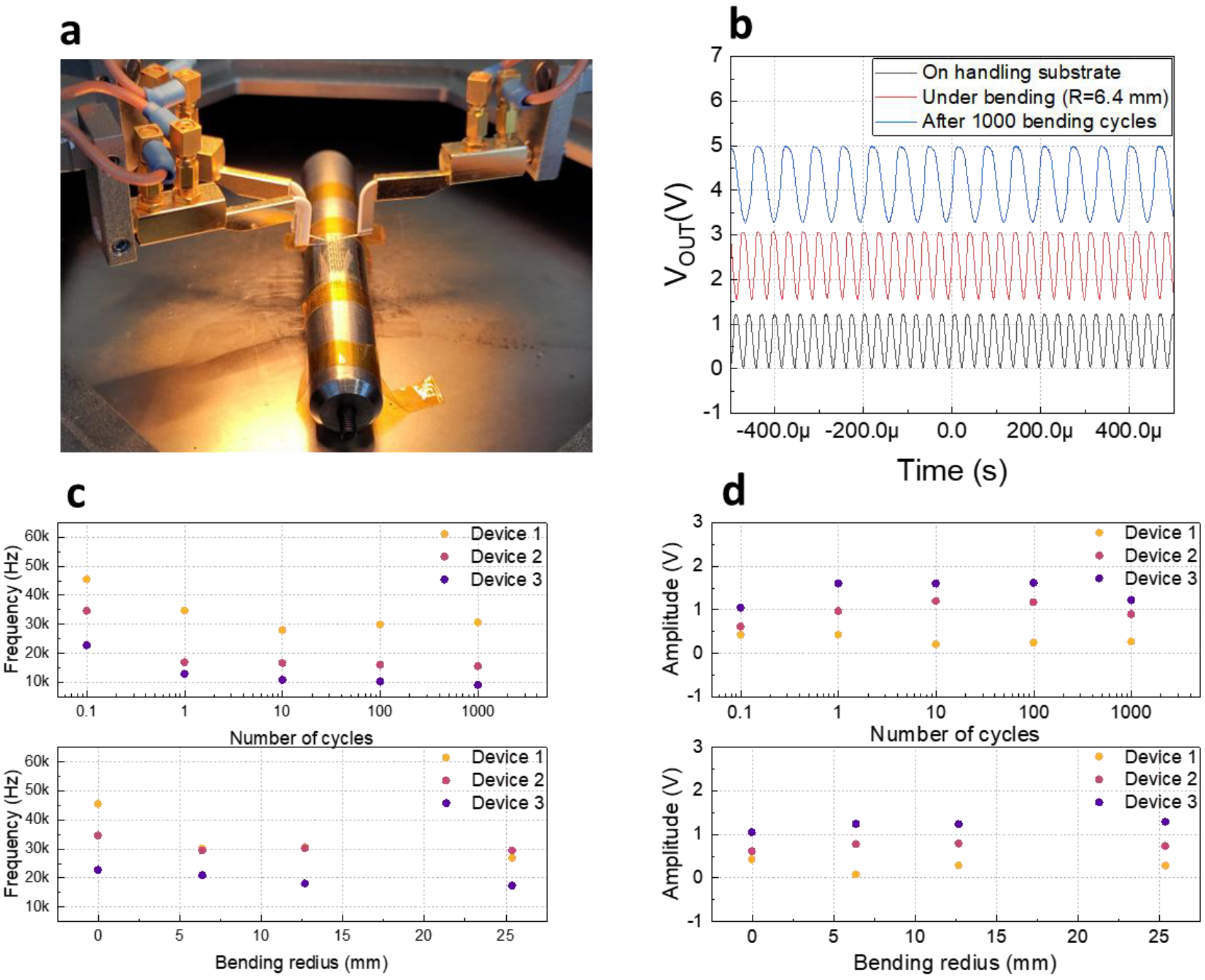

**Figure S4** Bending test of three-stage ring oscillators. (a) Measurement of TMDC-ring oscillator on a PI substrate while bent around a metallic cylinder with a radius of 6.4 mm. (b) Oscillator output signal at $V_{DD}$ = 10 V in different conditions. The black curve displays the output performance when still attached to the handling substrate, the red curve corresponds to the output while bent at $r = 6.4$ mm, and the blue curve shows the performance after 1,000 bending cycles measured in a flat condition. (c) and (d) Oscillation and amplitude frequency of three distinct ring oscillations biased with $V_{DD} = 10$ V, respectively. Bending test of individual NMOS and PMOS FETs fabricated by the same process are reported in [14].

# CMOS pass gate and multiplexors

Multiplexers commonly referred to as a MUXs were fabricated as another fundamental building block especially for sensor arrays. As a switch, the MUX efficiently routes one of several input signals to a single output, with the routing process controlled by control signals. As fundamental unit of a MUX the transmission gate is used here, also known as a pass gate. Its function is to selectively allow or block a signal level from the input to the output based on a control signal (C). A CMOS transmission gate consists of an NMOS and a PMOS transistor connected in parallel as illustrated in Figure S5a. In principle, one single transistor can work as a switch, but with certain limitations in transmitting the signal and therefore considered an imperfect switch. By using complementary transistors, the CMOS transmission gate combines the strengths of each transistor type, effectively addressing the limitations of each of them[9]. A fully integrated TMDC-based transmission gate has been successfully fabricated on both rigid and flexible substrates. Figure S5b presents an optical microscopy image of the fabricated circuit on a flexible substrate, highlighting key components such as the input, output, and control signal pads. In this case, the inversion of the control signal was externally controlled and not implemented within the chip. Figure S5c and S5d illustrates the dynamic transfer characteristics of the transmission gate on rigid and flexible substrates, respectively. The blue line represents the input voltage, the red line corresponds to the control signal, and the black line represents the output voltage. The output voltage shows ideal functionality of a transmission gate: it is equivalent to zero when the control signal at the gate is at logic 0, and equivalent to the input when the control signal is at logic 1. A fully integrated TMDC-based CMOS 2:1 MUX has been realized on flexible substrates. Figures S6a and S6b present a microscopic image of the multiplexer and its circuit diagram. In this configuration, an inverter is integrated into the circuit to perform in-situ inversion of the control signal. The multiplexer and inverter circuits are highlighted within blue and red boxes, respectively. The multiplexer and inverter circuits are demarcated by blue and red boxes, respectively. Figure S6c reports the experimental outcomes of the fabricated TMDC-based CMOS 2:1 MUX on flexible substrates. The green and blue lines represent the two inputs of the multiplexer, exhibiting a square and sine wave, respectively. The red line at the bottom of the graph is the control signal and the black line reports the output voltage, clearly demonstrating that when the control signal transitions from logic low to logic high, the output signal mirrors one of the inputs signals. The same circuit was also fabricated on a rigid substrate, exhibiting no significant difference in performance.

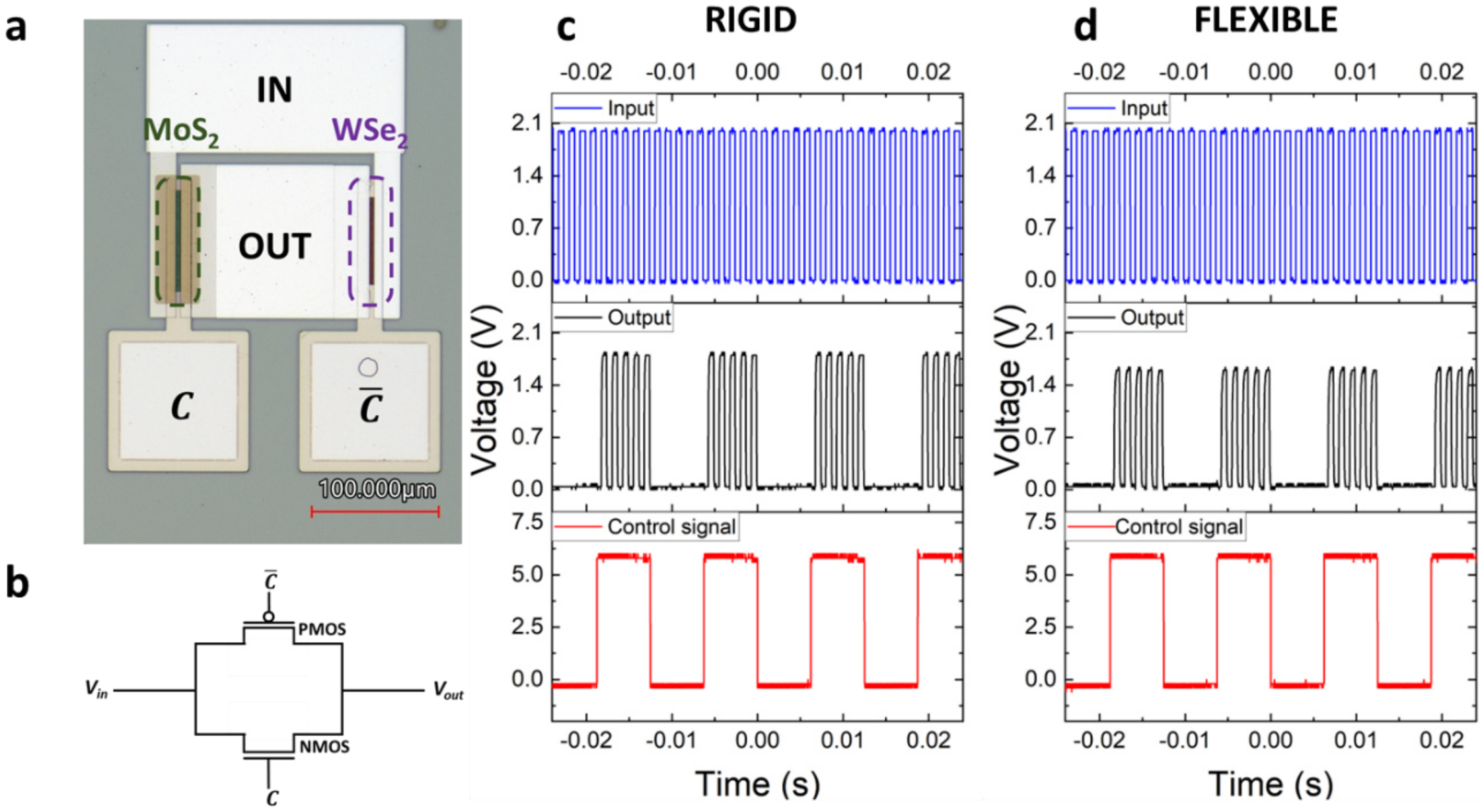

**Figure S5** Complementary logic transmission gate. (a) Optical microscopy image of a TMDC-based transmission gate on a flexible substrate. Key features such as input (IN), output (OUT), control signal pads (C and C), and the two-channel materials are marked in the image. (b) Transmission gate circuit diagram. Dynamic performance analysis of the transmission gate shown on (c) a rigid and (d) a flexible substrate, respectively. The blue line represents the input signal, the red line corresponds to the control signal, and the black line illustrates the output signal.

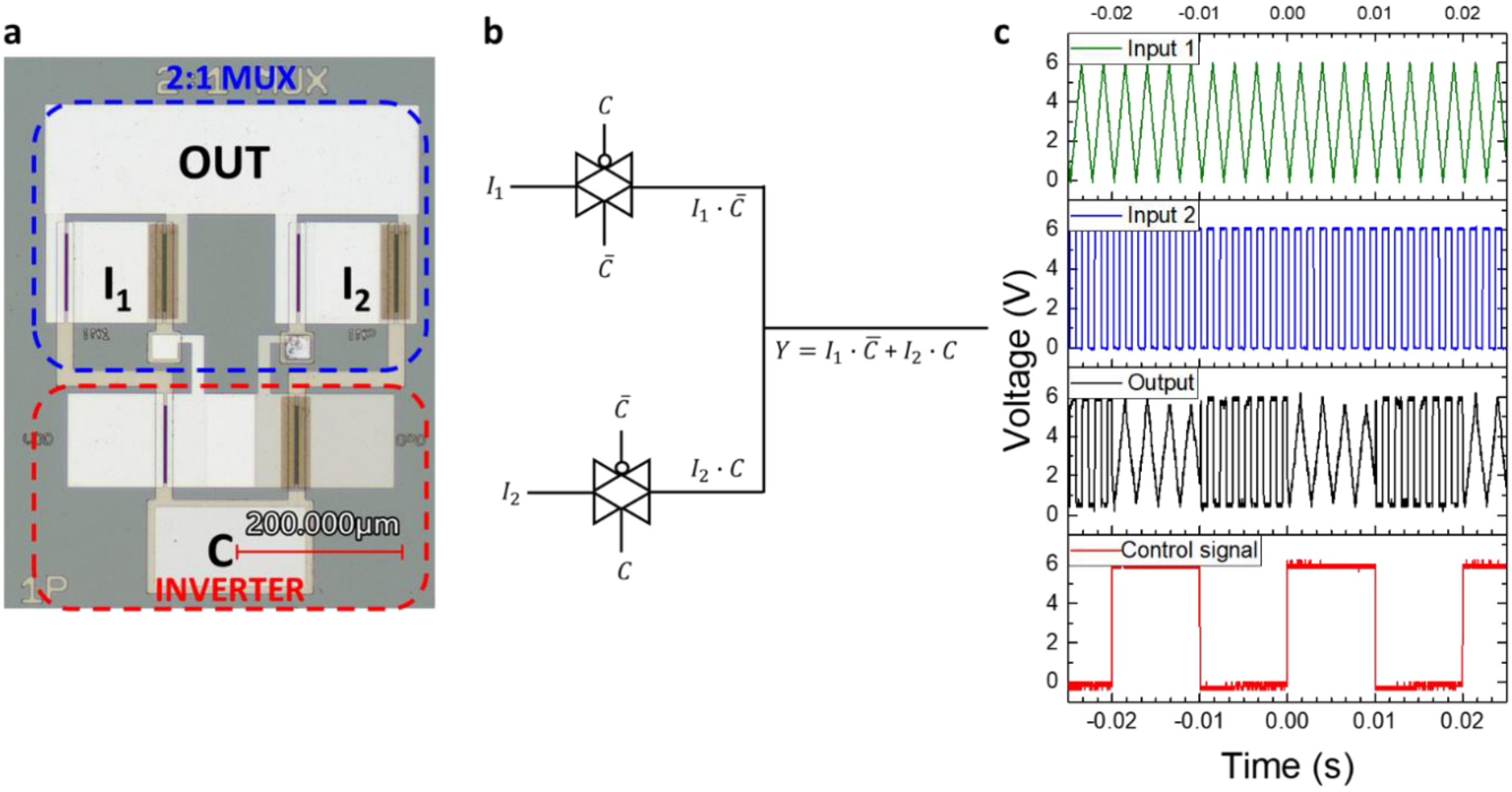

**Figure S6** (a) Optical microscopy image of a TMDC based 2:1 MUX on a flexible substrate. The multiplexer and inverter circuits are highlighted with a blue and red square, respectively. Input 1 ($I_1$), input 2 ($I_2$), output (OUT), control signal pads (C) are marked in the picture. (b) 2:1 MUX circuit schematic. (c) Dynamic performance of the circuit. The green and blue lines represent the inputs, while the black and red lined indicate the output and control signal, respectively.

## Simulation of CMOS circuits

To simulate the CMOS circuit, first we have used a Verilog-A (VA) model for 2D material-based FETs as presented in [25]. We have fitted the $I_{\mathrm{DS}}$-$V_{\mathrm{GS}}$, and $I_{\mathrm{DS}}$-$V_{DS}$ characteristics of both NMOS and PMOS devices (see Fig. S7 a and b). We used extracted VA model to simulate ring oscillator circuit as presented in Fig 2 (e). The output waveform is shown in Fig. S7 (c) for a supply voltage of 5V.

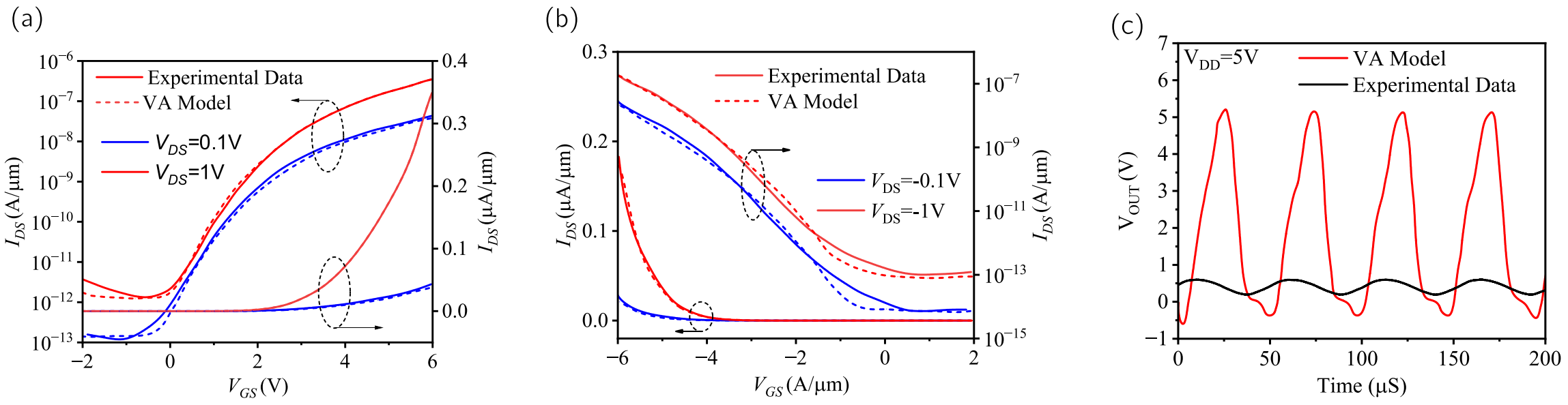

Fig. S7. Transfer characteristics of (a) NMOS (b) PMOS using VA model and experimental data (c) three stage ring oscillator output waveform for a supply voltage of 5V.

It can be observed that the frequency of the simulated waveform match with the experimental waveform frequency at supply voltage 5V (20.80 kHz). The overshoot and undershoot in waveform is attributed to the miller effect due to gate-to-drain capacitance.

We have also designed a CMOS SRAM circuit using the extracted Verilog-A model as presented in Fig. S8 (a). The voltage transfer characteristics of the SRAM cell is presented in Fig. S8 (b). The read and write operation of SRAM is shown in Fig. S8 (c) and Fig. S8 (d), respectively.

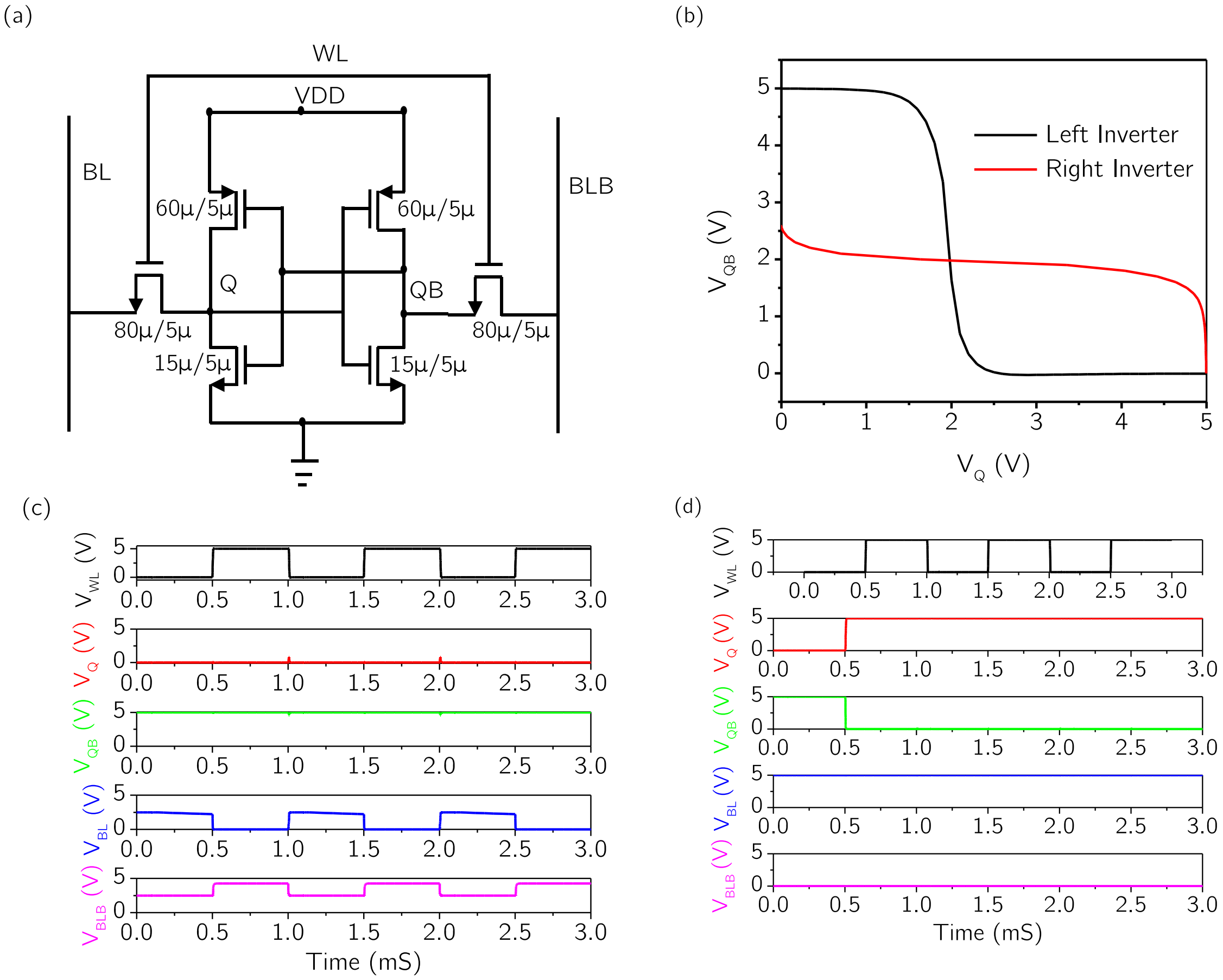

Fig. S8. CMOS SRAM Cell (a) design (b) voltage transfer characteristics (c) read operation (d) write operation

A simulation of pass gate logic using the extracted Verilog-A model is presented in Fig. S9 below.

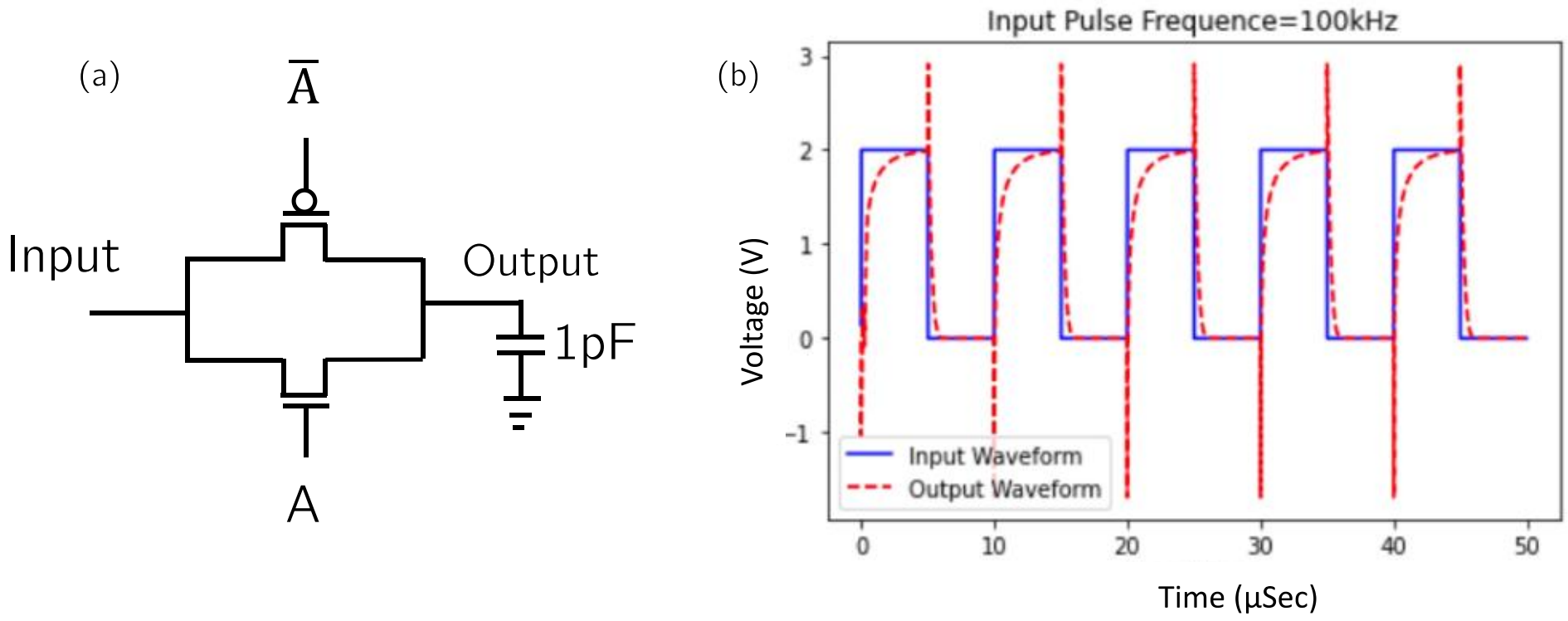

Fig. S9. (a) CMOS Pass Gate logic (b) input-output waveform